\pdfoutput=1
\documentclass[sigplan,10pt,nonacm]{acmart}

\usepackage[most]{tcolorbox}
\usepackage{subcaption}
\usepackage{enumitem}
\usepackage{flushend}

\newcommand{\sysname}{Jenga~}
\newcommand{\sysnamex}{Jenga}

\newcommand{\mypar}[1]{\noindent {\em \textbf{#1}\/}}

\DeclareRobustCommand{\mybox}[2][gray!20]{
\begin{tcolorbox}[
        left=0pt,
        right=0pt,
        top=0pt,
        bottom=0pt,
        colback=#1,
        colframe=#1,
        width=\dimexpr\linewidth\relax,
        enlarge left by=0mm,
        boxsep=1pt,
        arc=0pt,outer arc=0pt,
        ]
        #2
\end{tcolorbox}}

\title{\sysnamex: Cheap Memory Compaction, Wherever the Blocks May Fall}
\renewcommand{\shorttitle}{}

\author{Konstantinos Mores}
\affiliation{%
  \institution{National Technical\\University of Athens}
  \country{Greece}
}
\email{kmores@cslab.ece.ntua.gr}

\author{Stratos Psomadakis}
\affiliation{%
  \institution{National Technical\\University of Athens}
  \country{Greece}
}
\email{psomas@cslab.ece.ntua.gr}

\author{Chloe Alverti}
\affiliation{%
  \institution{National Technical\\University of Athens}
  \country{Greece}
}
\email{xalverti@cslab.ece.ntua.gr}

\author{Georgios Goumas}
\affiliation{%
  \institution{National Technical\\University of Athens}
  \country{Greece}
}
\email{goumas@cslab.ece.ntua.gr}

\author{Nectarios Koziris}
\affiliation{%
  \institution{National Technical\\University of Athens}
  \country{Greece}
}
\email{nkoziris@cslab.ece.ntua.gr}

\renewcommand{\shortauthors}{Mores et al.}

\begin{document}

\begin{abstract}
Memory compaction recovers physical memory contiguity through page migration, enabling the Linux kernel to satisfy large contiguous allocations on fragmented systems.
We characterize Linux memory compaction and find that inefficient selection of migration candidates increases compaction work and allocation latency.
We identify mapcount, i.e., the number of page table entries referencing the pages within a block, as a key driver of compaction latency alongside occupancy, the number of allocated pages of the block.
Based on these observations, we present \sysnamex, a metadata-driven extension to Linux memory compaction that enables efficient, cost-aware candidate selection.
\sysname maintains an index that groups memory blocks into buckets of estimated compaction cost based on occupancy and aggregate mapcount, updated incrementally as pages are allocated, freed, and mapped, allowing compaction to prioritize low-cost candidates.
By decoupling source selection from destination placement, \sysname is able to cheaply discover these candidates regardless of their physical location, without physical memory scans.
\sysname increases compaction goodput, the contiguity recovered per unit of time, and makes direct compaction practical for synchronous fault-time 2\,MiB THP allocations.
We implement \sysname in Linux v6.18 and evaluate it under controlled fragmentation scenarios using memory intensive and latency sensitive applications.
Our evaluation shows that we are able to increase compaction goodput on fragmented systems by 2.58$\times$ on average, allowing TLB-intensive applications to sustain performance by enabling 2\,MiB contiguity generation for THP fault-time allocations.
\end{abstract}

\maketitle

\section{Introduction}
\label{sec:intro}
As physical memory allocations of different sizes and lifetimes are interleaved, in the course of a machine's uptime, physical memory becomes fragmented, limiting the availability of sufficiently large contiguous regions~\cite{contiguitas,mansi2024characterizingphysicalmemoryfragmentation}.
Linux addresses this problem through memory \emph{compaction}, which migrates resident pages to consolidate free space.
Recovering contiguity, however, consumes processor cycles and memory bandwidth, can stall applications accessing the migrated pages, and may delay the allocation that triggered it~\cite{illuminator,ingens,cbmm,trident,mega,contiguitas}.

Linux memory compaction employs two scanners, that advance from opposite ends of the physical address space, searching for \emph{source} memory blocks in lower physical memory to evacuate to free \emph{destination} pages in upper physical memory (\S\ref{sec:background}).
We characterize Linux memory compaction via controlled fragmentation experiments, and identify limitations and inefficiencies of the current approach (\S\ref{sec:motivation}).
For example, Linux routinely chooses to evacuate densely occupied blocks despite the availability of sparser lower-cost candidates, requiring more migrations to produce the same requested contiguity, thus reducing compaction \emph{goodput}.

Prior work examines compaction through the lens of optimizing large page management.
Illuminator~\cite{illuminator} and Contiguitas~\cite{contiguitas} address the issue of unmovable pages that render blocks of memory inadmissible to compaction.
MEGA~\cite{mega} and Trident~\cite{trident} focus on optimizing periodic background compaction for large page contiguity generation.
MEGA~\cite{mega} guides background 2\,MiB compaction with a per-block cost-benefit score based on occupancy, age, and utilization, attempting to balance contiguity generation with system interference.
Trident~\cite{trident} instead focuses on 1\,GiB compaction, using occupancy to pair sparsely occupied sources with densely occupied destinations to reduce copying and avoid futile evacuation.
These systems establish that migration candidate selection substantially affects compaction efficiency, but they mostly focus on background compaction off the fault path.

Our characterization (\S\ref{sec:motivation}) separates the work of unmapping resident pages, finding and isolating migration destinations, and actually copying page contents.
Our first insight is that occupancy captures only part of the compaction cost.
Occupancy indicates the potential volume of data movement.
Migrating a mapped page also requires locating and updating its page-table mappings and coordinating translation invalidation.
Its \emph{mapcount}, the number of page-table mappings that reference that physical page, provides additional information about this work.
Consequently, blocks with similar occupancy can have different migration costs.
Our second insight is that low-cost candidates must also be inexpensive to discover.
The effort spent finding a suitable block adds to the time required to recover it and reduces the rate at which compaction can make progress.

These insights guide \emph{\sysnamex}, a metadata-driven extension to Linux memory compaction that tracks occupancy and mapcount information of physical memory blocks and indexes them in buckets of similar compaction cost.
\sysname uses the resulting compaction cost estimate for fast source candidate selection.
Allocation and free events update occupancy, and similarly changes to page mappings update the tracked mapcount information.
When an update moves a block into a different cost class, \sysname transfers its entry to the corresponding bucket.
This incremental organization makes the cost classes available at compaction time without requiring a fresh scan of the zone to rank potential candidates.

When compaction is requested, \sysname consults the lowest-cost nonempty buckets and selects source candidates independently of physical address order and the progress of the destination scanner.
Each candidate is checked against its current state rather than rejected solely because an earlier scan marked it as ineligible for compaction.
Thus, sparsely occupied blocks remain discoverable even when their free pages are scattered within the block or the block lies outside the reach of Linux source scanner.
The bucket index complements the cost model by reducing candidate-discovery work, as well as directing migration toward low-cost sources.

\sysname thus reduces both components of compaction latency: finding candidates and moving them.
This brings compaction latency low enough to become practical for the fault path, so 2\,MiB THP faults on fragmented systems can obtain large pages when memory is allocated, rather than after background work catches up.
The same properties raise compaction \emph{goodput}, the contiguity recovered per unit of compaction time, which also benefits background compaction.

We implement \sysname in Linux v6.18 and evaluate it on an Intel Xeon server.
Our evaluation uses controlled fragmentation experiments to isolate the effects of occupancy, mapcount, and the physical placement of free memory on compaction and allocation latency.
\sysname improves overall performance for memory-intensive applications by up to 1.34$\times$ and increases Redis throughput by 58.5\% while reducing its p99 request latency by 18\%, under fragmentation.

\section{Background}
\label{sec:background}
Large pages reduce the address translation overhead of virtual memory, but each large page requires a physically contiguous, aligned memory region.
As allocations of different sizes and lifetimes interleave over a machine's uptime, free memory becomes scattered.
Thus a system may have ample free memory yet be unable to satisfy a single 2\,MiB allocation~\cite{contiguitas,mansi2024characterizingphysicalmemoryfragmentation}.
Linux recovers contiguity through memory \emph{compaction}, a defragmentation mechanism which relocates allocated pages to consolidate free space.
This section describes how Linux organizes physical memory (\S\ref{sec:bg-memory}), how compaction chooses what to relocate (\S\ref{sec:bg-compaction}), what relocating a page involves (\S\ref{sec:bg-migration}), and the interaction of large page allocations with compaction (\S\ref{sec:bg-thp}).

\subsection{Physical Memory Organization}
\label{sec:bg-memory}
Linux organizes the physical memory into \emph{zones}, regions with different allocation constraints.
Within each zone, a buddy allocator tracks free memory in lists of power-of-two-sized chunks.
Linux also groups physical pages into fixed-size, aligned \emph{pageblocks}, which carry migration-type classifications and compaction hints.
Each pageblock contains 512 base 4\,KiB pages, spanning 2\,MiB.
A pageblock is a management unit and can contain both allocated pages and free pages of varying orders.
We use \emph{occupancy} to denote the number of allocated base pages in a pageblock.

\begin{figure}[t]
  \centering
  \includegraphics[width=\linewidth]{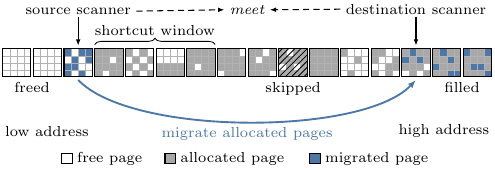}
  \caption{Linux compaction within a memory zone. The source scanner evacuates pageblocks from the low end to the destination scanner free pages at the high end. The source scanner can jump only within a window ahead of it, and skips pageblocks marked by earlier failed attempts. Compaction ends when the two scanners meet or the requested contiguity has been recovered.}
  \label{fig:compaction-overview}
\end{figure}

\subsection{Memory Compaction}
\label{sec:bg-compaction}
Memory compaction consolidates free space by relocating allocated pages.
Linux compacts each zone independently, using two scanners that start at opposite ends of the zone and advance toward each other (Figure~\ref{fig:compaction-overview}).
The \emph{migration scanner} identifies source pages to relocate, while a \emph{free scanner} finds and reserves free destination pages.
Allocated pages move toward the upper end of the zone and free space accumulates at the lower end.
Compaction ends as soon as a free region of the requested size exists, or when the two scanners meet, at which point the entire zone has been traversed.

Linux supplements these scans with per-zone heuristics that reduce search effort.
A bounded probe of selected buddy free lists seeks source pageblocks that already contain free space, with the aim of reducing the number of resident pages that must move.
Per-pageblock \emph{skip hints} allow scans to bypass blocks deemed unsuitable during earlier isolation attempts.
These hints can persist across compaction invocations until reset, although some compaction paths ignore them.
Cached scanner positions and retained hints allow subsequent attempts to reuse information from previous searches.

\subsection{Page Migration}
\label{sec:bg-migration}
Page migration first isolates source pages and obtains suitable destinations.
The kernel uses reverse-mapping (\emph{rmap}) information to locate the corresponding page-table entries and temporarily replaces mappings with \emph{migration entries}, coordinating translation invalidation before copying the contents.
A physical base page may have multiple page-table mappings (\emph{mapcount}), either within one address space or across several processes.
It then restores mappings to the destination pages and releases the original physical pages.
Virtual addresses remain unchanged, but accesses to a page under migration may wait for the operation to complete~\cite{linux-page-migration}.
Unmovable allocations, pinned references, and transient conditions such as lock contention and page writeback can prevent or postpone migration.

\subsection{Compaction in the Allocation Path}
\label{sec:bg-thp}
Compaction runs in two contexts.
\emph{Direct} compaction is performed by an allocation, when there is not sufficient contiguity in the system to satisfy it.
\emph{Background} compaction is performed by a dedicated kernel thread (\emph{kcompactd}), off the critical path of any allocation, although it might be triggered by contiguity pressure created by allocation requests.

For 2\,MiB THP~\cite{linux-thp} fault-time allocations, Linux will attempt to allocate an aligned and contiguous 2\,MiB memory block.
If no free pageblock is available, due to external fragmentation, the fault handler may perform direct compaction while the faulting thread waits.
If compaction fails or is not attempted, the fault falls back to smaller allocations.
Whether faults attempt compaction is decided by a static policy, chosen by the administrator system-wide or by the application per memory region.
The policy does not take into account how much work compaction would require at the time of the fault.
A system configured to compact at fault time therefore accepts whatever latency compaction incurs, while one configured not to forgoes huge pages whenever memory is fragmented.

\section{Motivation}
\label{sec:motivation}
We characterize Linux memory compaction via controlled fragmentation experiments and attempt to answer three questions:
\begin{itemize}
\item What makes a memory block expensive to evacuate (\S\ref{sec:motiv-cost})?
\item Does Linux find the low-cost candidates (\S\ref{sec:motiv-selection})?
\item How does its choice affect large page (THP) allocations at fault time (\S\ref{sec:motiv-thp})?
\end{itemize}

As described in detail in Section~\ref{sec:methodology:fragmentor}, we use a fragmentation tool that fills memory with movable user pages and then frees selected base pages, setting the occupancy of each pageblock precisely.
To control mapcount, the tool additionally maps selected pages from multiple contexts.
We then request 2\,MiB THP allocations and measure the latency of compaction per se and of the THP allocation overall on an unmodified Linux kernel.
Each experiment uses a fixed population of \emph{low-cost} pageblocks (low occupancy or low mapcount) and \emph{high-cost} pageblocks (high occupancy or high mapcount), and varies only where they are placed in physical memory (Figure~\ref{fig:compaction-overview}):
\begin{itemize}
  \item \textbf{Favorable:} low-cost pageblocks occupy the low end of the zone, where the source scanner starts.
  \item \textbf{Adversarial:} low-cost pageblocks occupy the high end of the zone, where the destination scanner starts.
  \item \textbf{Random:} low- and high-cost pageblocks are interleaved at random.
\end{itemize}

Because the three scenarios contain the same pageblocks, a policy that selected sources by cost would perform similarly in all three; any difference reflects a dependence on physical placement.
The random scenario shows whether this dependence extends beyond the adversarial case.
We vary occupancy and mapcount independently.
In the occupancy experiments all pages have the same mapcount, and in the mapcount experiments all pageblocks have the same occupancy.

\subsection{What Determines Evacuation Cost?}
\label{sec:motiv-cost}

\begin{figure}[h]
  \centering
  \begin{subfigure}[t]{0.75\columnwidth}
    \centering
    \includegraphics[width=\columnwidth]{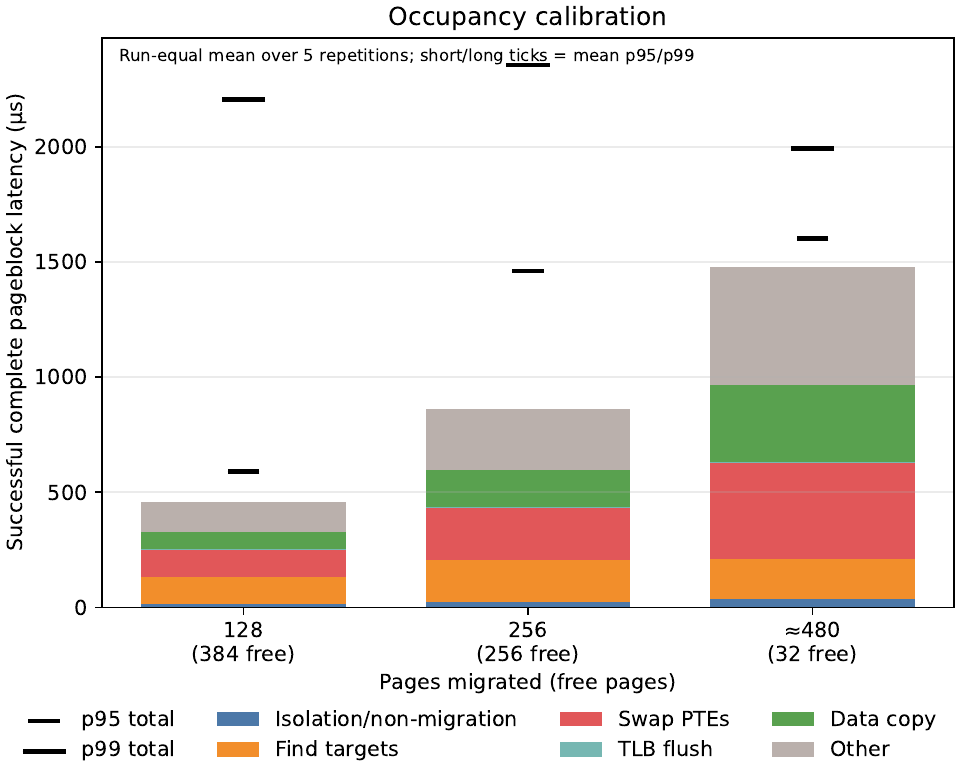}
    \label{fig:evac-cost-occupancy}
  \end{subfigure}
  \begin{subfigure}[t]{0.75\columnwidth}
    \centering
    \includegraphics[width=\columnwidth]{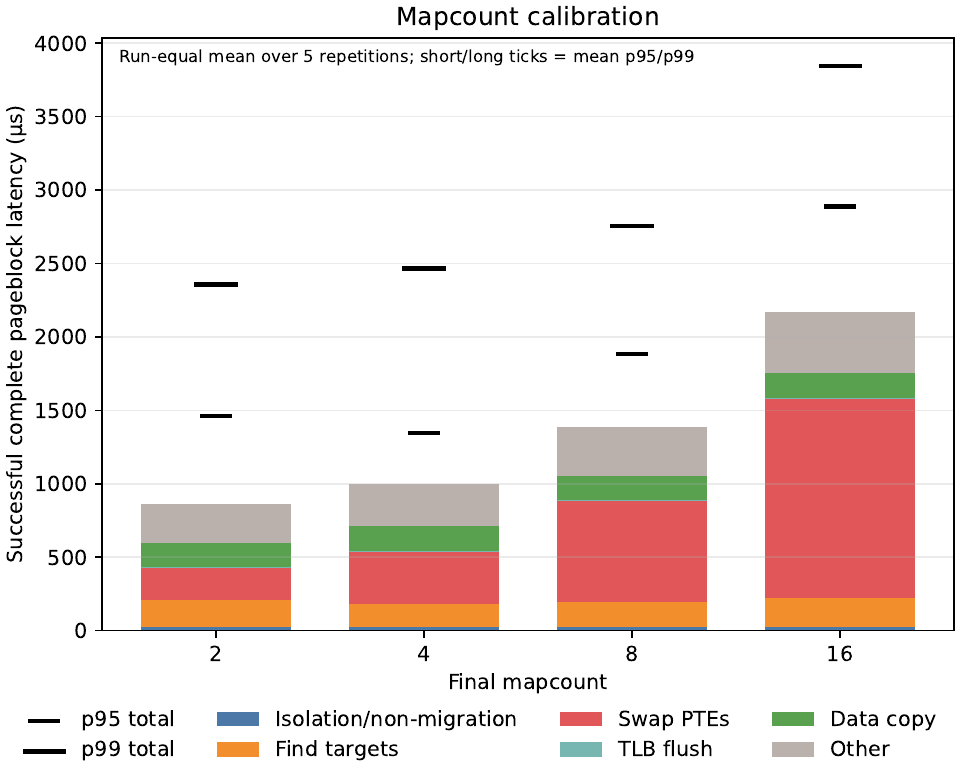}
    \label{fig:evac-cost-mapcount}
  \end{subfigure}
  \caption{Mean latency of successful compaction for a 2\,MiB pageblock on Linux, broken down by phase, as a function of (top) occupancy and (bottom) the mapcount of each page.}
  \label{fig:evac-cost}
\end{figure}

We instrument Linux compaction to break down the time attributed to successfully evacuated 2\,MiB pageblocks containing 4\,KiB base pages.
The breakdown separates page isolation, destination discovery, PTE manipulation, TLB invalidation, data copying, and residual work.
Figure~\ref{fig:evac-cost} shows the latency breakdown.

When varying occupancy, mean latency rises from approximately sub-ms to \textasciitilde1.5\,ms between the least and most occupied cases.
Copying cost increases with the number of migrated pages, but it accounts for only part of the total.
Finding free destination pages and manipulating mappings also consume substantial time.
Thus, evacuating a densely occupied block can incur considerably more work to recover the same 2\,MiB of contiguity.

When varying mapcount, mean latency increases again from sub-ms at mapcount 2 to over 2\,ms at mapcount 16.
Almost all of the increase comes from unmapping, the phase that must examine every mapping of every page.
Occupancy alone therefore leaves a substantial source of cost variation unaccounted for.
Two pageblocks with the same occupancy can thus differ in cost by as much as pageblocks whose occupancy differs several-fold, and a policy that ranks pageblocks by occupancy alone misorders them.
These results motivate combining occupancy with mapcount information when estimating compaction cost.

\mybox{The cost of evacuating a pageblock is largely determined by two factors that are inexpensive to track: its occupancy and the mapcount of its pages.}

\subsection{Finding Low-Cost Candidates}
\label{sec:motiv-selection}

\begin{figure}[h]
  \centering
  \begin{subfigure}[t]{0.75\columnwidth}
    \centering
    \includegraphics[width=\columnwidth]{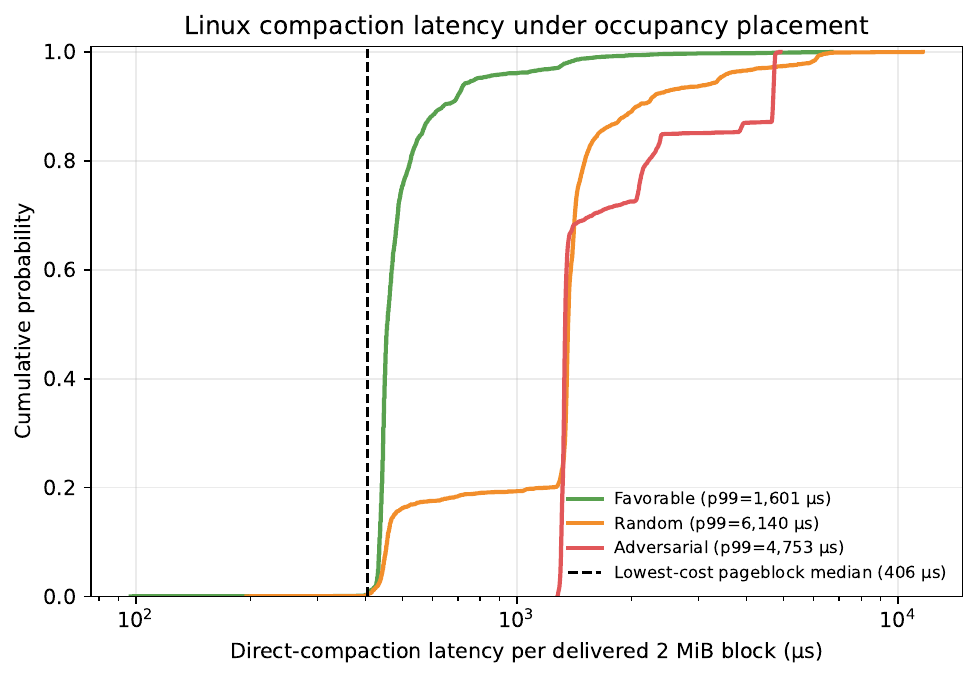}
    \label{fig:compaction-cdf-occupancy}
  \end{subfigure}
  \begin{subfigure}[t]{0.75\columnwidth}
    \centering
    \includegraphics[width=\columnwidth]{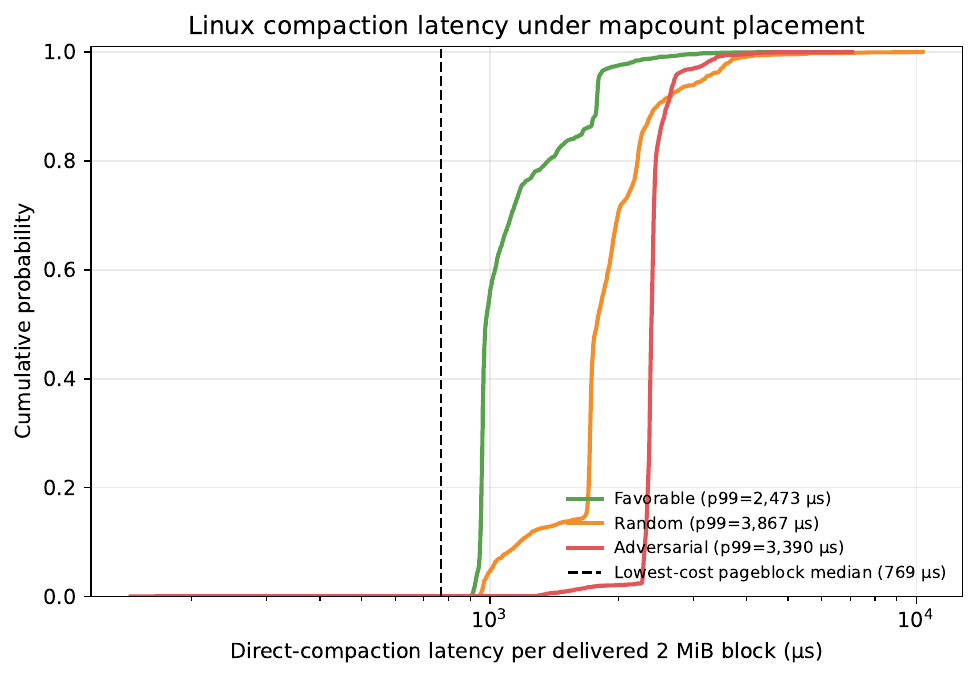}
    \label{fig:compaction-cdf-mapcount}
  \end{subfigure}
  \caption{Compaction latency per delivered 2\,MiB block on unmodified Linux under favorable, random, and adversarial placement of low-cost pageblocks. The dashed line shows the cost of evacuating the lowest-cost pageblocks.}
  \label{fig:compaction-cdf}
\end{figure}

\begin{figure}[h]
  \centering
  \begin{subfigure}[t]{0.75\columnwidth}
    \centering
    \includegraphics[width=\columnwidth]{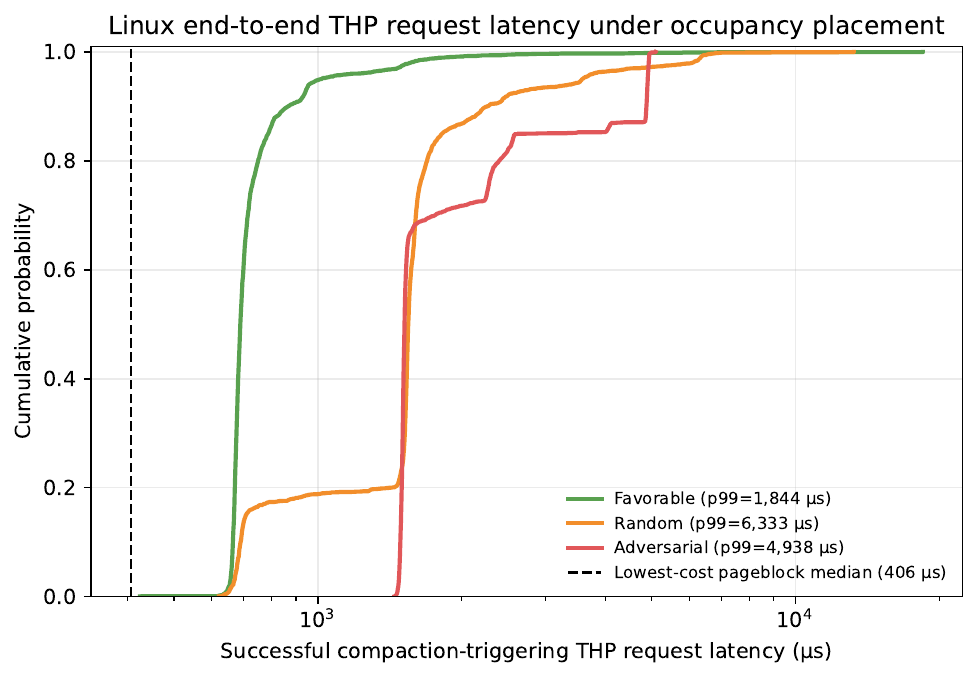}
    \label{fig:thp-cdf-occupancy}
  \end{subfigure}
  \begin{subfigure}[t]{0.75\columnwidth}
    \centering
    \includegraphics[width=\columnwidth]{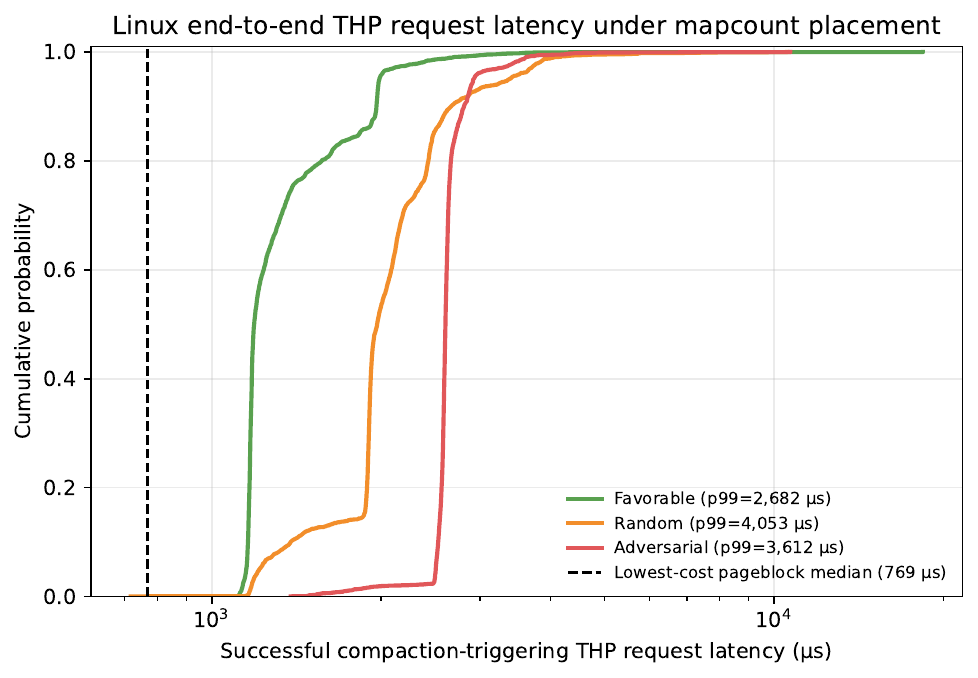}
    \label{fig:thp-cdf-mapcount}
  \end{subfigure}
  \caption{Overall THP allocation latency on unmodified Linux under favorable, random, and adversarial placement of low-cost pageblocks. The dashed line shows the cost of evacuating the lowest-cost pageblocks.}
  \label{fig:thp-cdf}
\end{figure}

Figure~\ref{fig:compaction-cdf} shows the compaction latency per delivered 2\,MiB block.
When low-cost pageblocks are placed where the source scanner starts, Linux evacuates them first and approaches the oracle.
When they are placed at the opposite end, compaction latency increases to multi millisecond values.
Linux takes longer per delivered block with the same pageblocks, and migrates more pages, reducing compaction goodput.
Random placement falls in between.
Linux's efficiency thus depends on where low-cost pageblocks lie, not on whether they exist.
This dependence follows from how Linux selects sources.

\textbf{\emph{First}}, the source scanner considers pageblocks largely in the order it encounters them.
Its heuristic shortcut notices a partly empty pageblock only if the pageblock contains a relatively large free chunk.
When high-cost pageblocks sit at the low end, they are evacuated first, regardless of cheaper alternatives elsewhere.
\textbf{\emph{Second}}, the source scanner stops where it meets the destination scanner, and the heuristic looks only at pageblocks close to it, leaving the rest of the zone to the destination scanner.
Low-cost pageblocks near the high end are therefore never considered as sources.
Worse, their many free pages make them exactly where the destination scanner collects targets.
Linux thus fills them with pages moved out of densely occupied pageblocks, spending work to consume contiguity that was almost available.
\textbf{\emph{Third}}, pageblocks marked unsuitable by an earlier attempt are skipped even after their contents change and they become good candidates.

The mapcount experiments expose a more basic limitation.
Linux does not consider mapcount at all.
Pageblocks with equal occupancy are indistinguishable to it, so it evacuates low-mapcount pageblocks first only when they happen to lie where the source scanner starts.

\mybox{Linux selects source pageblocks by physical position rather than cost. Its efficiency depends on where low-cost pageblocks reside, and it cannot distinguish pageblocks whose cost differs only in mapcount.}

\subsection{Interaction with the Allocation Path}
\label{sec:motiv-thp}
Candidate cost and discovery matter particularly when compaction runs on the allocation path.
As shown in Figure~\ref{fig:thp-cdf}, for a 2\,MiB THP allocation, unsuccessful searches and expensive migrations delay the requesting thread, even if fault handling ultimately falls back to smaller allocations.
Because the decision to compact is a static policy (\S\ref{sec:bg-thp}), the system either pays the tail latency of expensive attempts or forgoes THP fault allocations whenever memory is fragmented.
Linux and prior art~\cite{mega,trident,ingens} generally favor tail latency over contiguity, thus focus on background asynchronous compaction.
However, if compaction latency was bounded, the trade-off might reverse.

\mybox{Fault-time compaction inherits the cost of poor source selection of vanilla Linux. Bounding compaction latency via faster and better candidate selection could move compaction to an acceptable regime for fault-time synchronous allocations.}

\subsection{Implications}
\label{sec:motiv-implications}

These observations suggest two properties for cost-aware compaction, which guide the design of \sysname (\S\ref{sec:design}):
\begin{enumerate}
  \item \textbf{Rank by estimated cost.} Candidate pageblocks should be ordered by a cost estimate that combines occupancy and mapcount (\S\ref{sec:motiv-cost}).
  \item \textbf{Facilitate fast candidate discovery.} Low-cost pageblocks should be cheaply discoverable wherever they reside, regardless of address order or how far the scanners have progressed (\S\ref{sec:motiv-selection}).
\end{enumerate}

\section{Design}
\label{sec:design}

\begin{figure*}[t]
  \centering
  \includegraphics[width=0.85\linewidth]{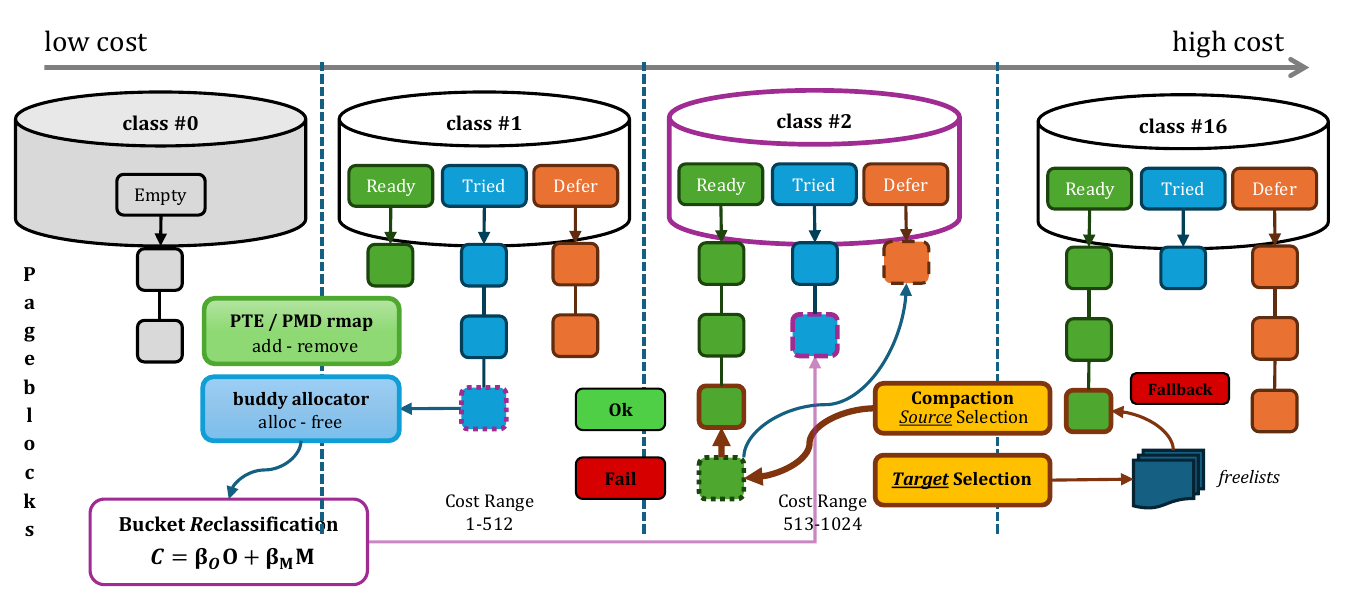}
  \caption{\sysnamex's priority-queue bucket index, that classifies and tracks pageblocks based on their estimated compaction cost. It guides both source selection toward low-cost candidates irregardless of their physical memory location and destination selection toward denser parts of the physical address space.}
  \label{fig:design}
\end{figure*}

In this section, we describe the design of \sysnamex, our metadata-driven, cost-guided approach to memory compaction.

The previous section established two requirements for cost-aware compaction: i) estimate both migration volume and mapping work, and ii) expose inexpensive candidates without scanning the zone.
\sysname addresses these requirements using an incrementally maintained cost index over pageblocks.
The index separates the choice of what to evacuate from where migrated pages are placed.
This allows us to bring compaction to a latency regime, where it can be tolerated for fault-time allocations, thus unlocking practical 2\,MiB THP contiguity generation at fault-time, as well as asynchronously.

\subsection{Design Goals}

\mypar{Low-overhead, cost-guided candidate selection.}
\sysname ranks pageblocks using an online estimate of their evacuation cost and makes low-cost candidates directly discoverable.
Maintaining and consulting this estimate must cost substantially less than the migration work it avoids.

\mypar{Location-independent candidate selection.}
The two-scan\-ner approach restricts which pageblocks can act as sources and
destinations according to their physical position.
\sysname decouples source selection from destination placement so that a low-cost source remains usable regardless of where it lies in the zone.

\mypar{Adaptive failure handling.}
A persistent failure hint can become stale as a pageblock changes, whereas discarding all failure information causes repeated work.
\sysname records recent failures explicitly, reactivates candidates when allocator activity provides evidence of a material change, and retries failures fairly when necessary.

\subsection{Design Overview}
Figure~\ref{fig:design} provides an overview of \sysnamex.
\sysname maintains two online cost signals for every 2\,MiB pageblock: i) occupancy, which captures how many pages must be evacuated, and  ii) aggregate mapping count, which captures the page-table work associated with moving them (\S\ref{sec:design:metadata}).
A cost model combines these signals, and a per-zone bucketed index, in the form of a priority queue, groups pageblocks into ordered
cost classes.
This organization avoids sorting or scanning the zone when compaction begins.

For each attempt, \sysname claims the lowest-cost eligible source (\S\ref{sec:design:source}).
It first obtains destinations through a bounded search of the buddy allocator's free lists (\S\ref{sec:design:target}).
If that search cannot provide enough pages, \sysname claims pageblocks from the opposite end of the cost order and isolates their free pages.
\sysname therefore evacuates pageblocks that are cheap to empty while preferentially filling pageblocks that are already dense or expensive to move.

Pageblocks that fail isolation or migration are marked as deferred instead of being returned immediately to the candidate set.
Pageblocks processed without a recorded failure are retained on the tried list,
preventing duplicate work by concurrent compactors.
We describe how these pageblocks are reinstated in Section~\ref{sec:design:filtering}.
Exclusive claiming prevents concurrent selection of the same pageblock—or its simultaneous use as both source and target—without holding \sysnamex’s metadata lock during compaction.
\sysnamex’s compaction terminates when it succeeds, exhausts the available ready candidates, or reaches the allocation context's compaction budget (\S\ref{sec:design:term}).

\subsection{Metadata Organization}
\label{sec:design:metadata}

\subsubsection{Pageblock Metadata}
\sysname tracks online compaction cost metadata with every pageblock.
Its occupancy signal is derived from updates to the buddy allocator and represents the number of pages  that must be removed before the pageblock becomes free.
Its mapping signal is the aggregate number of user page-table mappings associated with the resident pages.
The latter approximates the reverse-mapping, page-table update, and translation-invalidation work that occupancy alone cannot distinguish.

\sysname combines the two signals into a weighted cost score.
The score is a relative ranking rather than a prediction of exact migration latency, as transient conditions such as page pinning, page writeback, and lock contention are detected only when a candidate is validated or attempted.

The metadata are updated incrementally as pages enter or leave the buddy allocator and as user mappings are installed or removed.
An update that crosses a cost-class boundary immediately reclassifies the affected pageblock.
\sysname thus distributes metadata maintenance over ordinary memory management events rather than reconstructing pageblock state anew when a new compaction attempt begins.

\subsubsection{Priority Queue Buckets}
Each memory zone organizes its pageblocks in a bucketed priority queue whose buckets represent increasing ranges of the cost score.
Buckets are unordered internally, so \sysname promises a cost class rather than an exact total order.
It uses finer ranges in the low-cost region, where distinguishing between attractive candidates matters most, and progressively coarser ranges over the long mapping-count tail.
This bounds index traversal and reclassification overhead while preserving useful resolution among inexpensive candidates.

Within each cost class bucket, tracked pageblocks are separated into three states.
\emph{Ready} pageblocks are eligible compaction candidates for selection, \emph{Tried} pageblocks have already been processed or traversed by other concurrent compaction attempts,
and \emph{Deferred} pageblocks are pageblocks that have recently encountered a condition likely to prevent evacuation.
Pageblocks currently selected by a compaction run are tracked separately per-zone.
Claimed and deferred pageblocks retain their current cost classification even though they are not eligible for selection.

At any given time there may be multiple concurrent compaction attempts within a zone.
We term these overlapping compaction attempts a \emph{shared compaction round}.
The first compaction attempt begins the round and subsequent compaction attempts join it.
Tried pageblocks remain ineligible while any compaction participant is active.
Later, when a new round begins, they are marked ready again, allowing them to be reevaluated as compaction candidates, without duplicating work within a round.

Metadata storage grows with the number of pageblocks, but candidate lookup examines the fixed cost-class index rather than memory in proportion to zone size.
Each state change touches only the affected pageblock, and expensive isolation and migration work occurs outside the metadata critical section.

\subsection{Selecting a Source Candidate for Evacuation}
\label{sec:design:source}
A source is a pageblock whose allocated pages will be evacuated to create a contiguous pageblock-order allocation.
Source selection starts at the lowest cost bucket $B_1$ and searches until it encounters the first ready pageblock.

After selection, the source is atomically removed from its ready list and placed on the per-zone claimed list.
Claiming establishes exclusive ownership for compaction selection purposes, but the compaction context does not hold the queue lock while scanning or migrating the pageblock.

\sysname then follows the Linux compaction path, performing the usual source-suitability checks and attempting to isolate and migrate the movable pages of the selected block.
When processing completes without an isolation or migration failure, the source is placed on its bucket's tried list, in order to not be selected again in the same shared compaction round.
Fully processing a pageblock does not guarantee the creation of a pageblock order free page. A transient allocation might be serviced from the pageblock being evacuated, denying the creation
of a huge page.
If the source fails a relevant candidate, isolation, or migration operation, it is instead placed on the deferred list.

\subsection{Selecting Migration Targets}
\label{sec:design:target}
After isolating source pages, compaction needs free destination pages to migrate the isolated pages to.
\sysname implements a target policy with two stages: a fast buddy allocator search, followed by a cost-guided bucket fallback.

If the buddy allocator already contains suitable free pages, searching the pageblock index first would add unnecessary metadata work.
The bucket fallback is used only when the fast path cannot supply enough destination pages.

\mypar{Buddy allocator fast path.}
The fast path searches the zone's buddy free lists for suitable pages.
Unlike a directional free-page scanner, this search is not constrained by a free-scanner pointer or by the location of the migration source, which might lead the fast path to fail early.
\sysname can use free pages from anywhere in the zone, allowing for a more aggressive fast-path search.

The only placement restriction is that the destination must not belong to a currently claimed pageblock.
This zone-wide fast path is central to decoupling source selection from the traditional scanner-overlap condition.
A low-cost source can be evacuated using any suitable free pages already available in the zone, regardless of their physical position relative to the source.

\mypar{Fallback to the bucket index.}
If the buddy allocator fast path does not supply enough pages, \sysname obtains additional targets from the pageblock buckets.
Target selection searches in the opposite direction from source selection, as selecting high-cost targets  tends to place migrated pages into pageblocks that are already dense or expensive to evacuate.
This preserves low-cost pageblocks as future source candidates and concentrates allocations instead of spreading them across  partially occupied pageblocks.

\subsection{Filtering Ineligible Candidates}
\label{sec:design:filtering}
While \sysname reduces the cost of source candidate search and selection, repeatedly scanning a pageblock that cannot currently be isolated can dominate compaction latency.
\sysname therefore separates pageblocks that have recently failed  from ordinary ready candidates.
A pageblock is moved to its cost bucket's deferred list when it fails a source-candidate check, encounters an isolation failure, or experiences a migration failure.

The intuition behind deferred state is that failure is likely to persist.
For example, a page may be pinned, temporarily outside the LRU, under writeback, or otherwise unavailable for migration.
Deferral prevents the next source lookup from immediately returning the same pageblock.

\sysname also detects a narrow form of hidden fragmentation.
While Linux tries to prevent mixing unmovable with movable allocations in a pageblock,
sometimes it is inevitable. In case of such an event, \sysname defers the pageblock, to avoid
wasteful migration work.

The deferred status of a pageblock is reset via two paths.
First, a deferred pageblock is reinstated when its cost bucket changes, due to a change in pageblock occupancy.
The intuition behind this  is that such a change might have cleared the condition that marked the pageblock as deferred in the first place.
For example, a previously pinned or unmovable allocation may have been released.
The pageblock then moves directly to the ready list of its new bucket.
Second, compaction may explicitly retry a bounded number of deferred pageblocks after no ready source remains.
A persistent per-zone cursor rotates selection across deferred buckets, while FIFO insertion rotates pageblocks within each bucket.
This prevents the lowest-numbered nonempty bucket from permanently consuming every retry opportunity.

A shared round identifier ensures that the same deferred pageblock is not retried twice in one round, including when multiple compaction attempts operate
concurrently.
At the start of a later round, the pageblock becomes eligible again even if its metadata has not changed.
This guarantees eventual reconsideration without placing all deferred pageblocks back on the ready lists at once.

Because these queue states explicitly encode \sysnamex's retry policy, bucketed compaction does not depend on the conventional pageblock skip hint for source selection.
This avoids maintaining two overlapping mechanisms that attempt to describe the same recent failures.

\subsection{Terminating Condition}
\label{sec:design:term}
As discussed previously, \sysname does not require migration and free-page scanner positions to overlap.
Source pageblocks are selected by estimated cost, while targets may come from anywhere in the zone.
Consequently, scanner overlap no longer provides a meaningful termination condition.

A compaction attempt terminates successfully when compaction forms or captures a pageblock-order allocation.
It terminates without success when no eligible source remains, no sufficient target can be found, a fatal migration condition is encountered (i.e. no destination pages available), or the applicable source budget is exhausted.
The budget depends on the compaction context.
Direct compaction during synchronous fault-time allocations for example receives a bounded number of ready and deferred candidates, in order to limit allocation-path work.
Asynchronous compaction searches all ready candidates and permits a broader, but still bounded, retry of deferred candidates.
Proactive background compaction may exhaust both sets, prioritizing allocation success over bounded latency.

\subsection{Concurrency and Serialization}
\label{sec:design:lock}
All bucket queues and pageblock metadata belong to a zone and are protected by a per-zone lock.
The lock serializes bucket transitions, queue-state changes, claim and release operations, deferred-cursor advancement, and shared-round management.
It is not held while pages are isolated or migrated.

Claiming is the primary mechanism for coordinating concurrent compaction attempts.
A source or target is removed from its current bucket list and placed on the zone's shared claimed list while holding the lock.
Another compaction attempt cannot thus select it through either the bucketed source path or the buddy allocator target fast path.

Occupancy and mapping updates may occur while a pageblock is claimed.
Such an update recomputes its cost and records its new bucket, but the pageblock remains on the claimed list.
When the operation completes, the pageblock is inserted into the ready, tried, or deferred list of its current bucket.
This ensures that concurrent accounting changes cannot return it to an obsolete cost class.

\subsection{Discussion, Limitations and Future Work}
\mypar{Memory Overhead.}
\sysname maintains one 48-byte metadata record per 2\,MiB pageblock. This
corresponds to 0.0023\% of physical memory, or 6\,MiB for the 256\,GiB
evaluation machine (\S\ref{sec:methodology}).

\mypar{SLO-aware direct compaction admission.}
Our evaluation targets anonymous 2\,MiB THP provisioning within one NUMA node.
By optimizing compaction candidate selection, we make direct compaction latency acceptable for fault-time synchronous allocations.
However, \sysname does not currently establish a hard bound on fault latency.
A future extension could use the cost model to reject fault-time compaction when its estimated cost exceeds an application-defined SLO, falling back to base pages instead.

\mypar{Deferred candidate selection.}
\sysname defers pageblocks after observing candidate-selection, isolation, or
migration failures, but does not record their underlying causes.
Conditions such as long-term page pins and writeback-heavy file-backed memory may
therefore persist until a later retry or metadata change causes the pageblock
to be reconsidered.
Additionally, at the moment \sysname inherits vanilla Linux approach of treating pages in per-cpu page lists (PCP lists) as ineligible for migration and compaction.
A future extension could also consider PCP pages, further increasing the pool of available compaction source candidates.

\mypar{Reverse-mapping cost model.}
Reverse-mapping cost depends not only on aggregate mapcount but also
on the number of VMAs traversed while evacuating a pageblock.
This would provide an additional cost-model signal, but we have not found a sufficiently
inexpensive way to maintain it online.

\section{Methodology}
\label{sec:methodology}

\subsection{Cost-Model Calibration}
We model the migration cost of a source pageblock as
\[
  C = \beta_0 + \beta_O O + \beta_M M,
\]
where $O$ is the number of occupied pages and $M$ is their total
mapcount. We calibrated the model using six controlled configurations
that independently varied pageblock occupancy and mapcount, repeating
each configuration five times. For each run, we selected completely
scanned pageblocks that were successfully evacuated without migration
failures, and used the median migration latency, occupancy, and mapcount
as one equally weighted observation. An ordinary least-squares fit
produced $\beta_O = 2.201~\mu\text{s/page}$ and
$\beta_M = 0.361~\mu\text{s/mapping}$, with $R^2 = 0.9984$.
Normalizing by the mapcount coefficient gives an
occupancy-to-mapcount weight ratio of $6.09{:}1$. We therefore use the
integer ordering cost:
\[
  C_{\mathrm{rank}} = 6O + M
\]
in the kernel. We omit the fitted intercept from
$C_{\mathrm{rank}}$ because the model is used to rank candidate
pageblocks rather than to predict their absolute migration latency.

\subsection{Fragmentation methodology}
\label{sec:methodology:fragmentor}
We implement a user-space application that creates controlled and persistent physical-memory fragmentation without requiring kernel modifications.
It runs immediately after each reboot, before the benchmark and other memory-intensive activity, so that it can claim most of the initially free memory from the selected NUMA node.
The fragmentation tool calculates the allocatable capacity from the zone's free pages and watermarks.
It then allocates 4\,KiB pages and uses Linux pagemap interface~\cite{pagemap} to associate these pages with their physical pageblocks.
Selected pages are released via \texttt{MADV\_DONTNEED}, while the fragmenter remains alive and retains the remaining pages for the duration of the experiment.
To construct a desired mapcount, it forks one mapper process per mapping.
Each process retains and faults only the pages assigned to its cost class, while the parent subsequently removes its own PTEs.
Consequently, every retained page is mapped by exactly the configured number of mapper address spaces.

\subsection{Fragmentation scenarios}
\label{sec:methodology:scenarios}
To evaluate sensitivity to physical placement, we construct two equally sized pageblock classes
and release 20GiB of fragmented memory. The occupancy scenario combines sparse and densely allocated pageblocks with 384 and 32 free pages respectively. Both have mapcount of one.
The mapping scenario fixes occupancy at 256 pages and mixes pageblocks with mapcounts one and sixteen. For each scenario, we place either the cheaper (favorable) or the expensive (adversarial) class near the lower PFN. For random both classes are distributed pseudo-randomly using a fixed seed. These scenarios aim to control which candidates Linux encounters first, while preserving the same cost class distribution.

\mypar{Application Fragmentation Setup.}
For the memory intensive applications and Redis the fragmented state contains four pseudo-randomly interleaved pageblock
classes. Occupancy-expensive pageblocks comprise 25\% of the controlled
blocks and retain 480 of 512 pages; occupancy-cheap blocks comprise 55\% and
retain 64 pages. Mapping-expensive and ma- pping-cheap blocks each comprise
10\%, retain 256 pages, and have final mapcounts of 16 and one, respectively.
All mapper workers remain idle. The fragmenter creates no deliberately free
2\,MiB (order-9) blocks and preserves 4\,GiB of explicit headroom. For each workload,
it releases fragmented memory equal to the workload's previously measured
peak RSS, rounded up to MiB, plus 2\,GiB. This provides sufficient capacity
for the workload while requiring THP allocation requests to be provisioned from fragmented physical memory.

\subsection{Experimental Setup}
\label{sec:experimental-setup}

We evaluate \sysname on a dual-socket Intel Xeon Silver 4314 CPU server with 32 physical cores and 256\,GiB of DRAM across two NUMA nodes.
All measured workloads and their memory allocations are confined to a single NUMA node.
SMT and Turbo Boost are disabled, the core frequency is fixed to 2.4\,GHz,  and power-saving idle states are disabled.
Automatic NUMA balancing and the NMI watchdog are also disabled.
The server is rebooted between experiments to reset physical memory fragmentation.

\begin{table}[t]
  \centering
  \small
  \caption{Evaluated workloads.}
  \label{tab:workloads}
  \begin{tabular}{@{}l p{0.7\columnwidth}}
    \toprule
    Workload  & Description \\
    \midrule
    Btree     & Lookups in a large in-memory B+tree index  \\
    GUPS~\cite{hpcc}      & HPCC RandomAccess: random read-modify-write updates to a large table \\
    Hashjoin  & In-memory hash join dominated by probes into a large hash table \\
    GAPBS~\cite{gapbps}    & Graph algorithms / kernels (Page Rank, Connected Components, Betweenness Centrality) \\
    Graph500~\cite{graph500}  & Breadth-first graph search (BFS) \\
    SVM~\cite{libsvm}       & Support Vector Machine training on the KDD2012~\cite{libsvm-data-kdd2012} dataset \\
    Redis~\cite{redis}     & In-memory key-value store \\
    \bottomrule
  \end{tabular}
\end{table}

\subsection{Workloads and Metrics}
\label{sec:methodology:setup}

\mypar{Fault-time THP provisioning.}
We evaluate the setting that motivates \sysnamex.
An anonymous page fault requests a 2\,MiB THP allocation, no free 2\,MiB block is available due to fragmentation, and the faulting thread performs direct compaction before it either obtains a 2\,MiB allocation or falls back to 4\,KiB base pages.
We construct each fragmented state with THP disabled, so that fragmentation neither creates large pages nor invokes compaction, and enable THP only for the measured phase.
We measure and report direct compaction performed on behalf of a faulting thread.
We compare \sysname with unmodified Linux v6.18 under the same configuration.

\mypar{Workloads.}
We use three sets of workloads.
\emph{Placement microbenchmarks} run on the favorable, random, and adversarial states of Section~\ref{sec:methodology:scenarios}.
A requester repeatedly faults in 2\,MiB-aligned regions, each requesting one 2\,MiB THP allocation, which isolates source selection from application behavior.
\emph{Memory-intensive applications} comprise eight memory-intensive workloads (Table~\ref{tab:workloads}), each run with and without fragmentation.
\emph{Redis} serves as an allocation-intensive latency-sensitive case study.
Starting from an empty instance, multiple clients issue concurrent \texttt{SET} requests with 2\,MiB values, placing THP provisioning on the request path.
The applications and Redis fragmentation is set up as described in Section~\ref{sec:methodology:scenarios}.
For each workload, the fragmenter releases fragmented memory equal to the workload's previously measured peak resident set size plus 2\,GiB, and leaves no free 2\,MiB blocks, so the workload has sufficient memory but must obtain 2\,MiB pages through compaction.

\mypar{Metrics.}
We measure \emph{THP allocation latency}, the time a faulting thread spends provisioning a 2\,MiB THP allocation, from the allocation request to its completion, including direct compaction and allocator work.
We report its distribution over successful requests that invoke direct compaction.
Failed attempts are reflected in goodput and THP coverage.

\emph{Goodput} is the 2\,MiB contiguity delivered per second of direct compaction.
We measure allocation requests that invoked direct compaction, and the time includes all direct compaction, including attempts that fail.
Goodput thus measures the contiguity recovered per unit of compaction time.
\emph{Slowdown} is the runtime of fragmented execution divided by that of an unfragmented one on the same kernel, so 1.0 means no overhead.
For Redis, we also report request throughput, request latency percentiles, and \emph{THP coverage}, the fraction of its memory backed by 2\,MiB pages at the end of the run.

\section{Evaluation}
\label{sec:eval}

\begin{figure}[h]
  \centering
  \begin{subfigure}[t]{0.85\columnwidth}
    \centering
    \includegraphics[width=\linewidth]{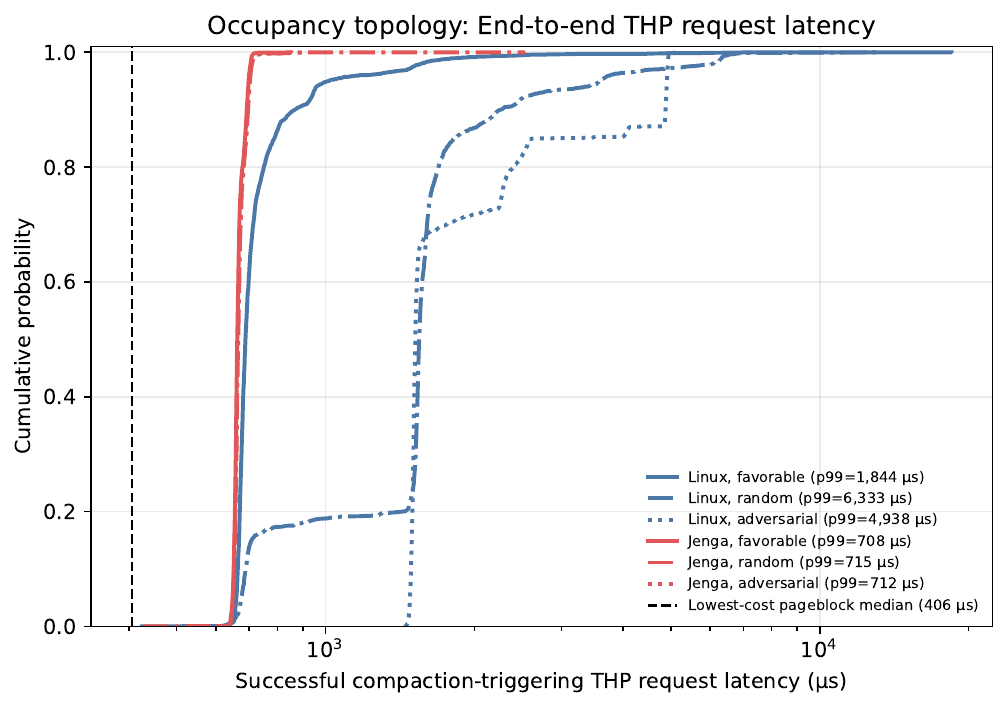}
    \caption{THP latency: variable occupancy.}
    \label{fig:eval-thp-occupancy}
  \end{subfigure}
  \begin{subfigure}[t]{0.85\columnwidth}
    \centering
    \includegraphics[width=\linewidth]{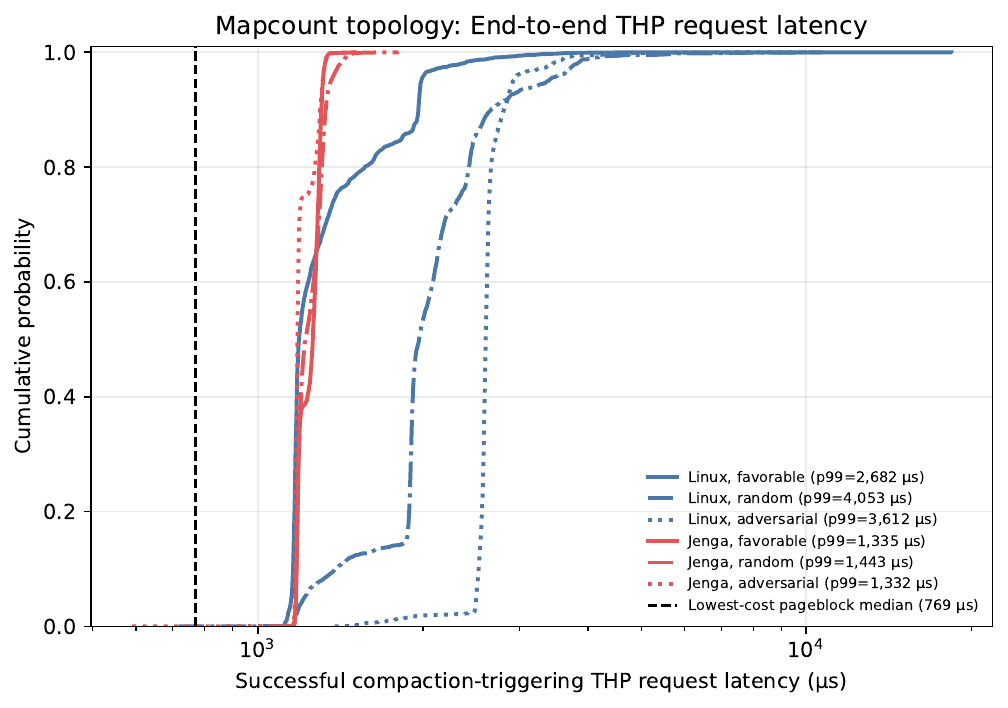}
    \caption{THP latency: variable mapcount.}
    \label{fig:eval-thp-mapcount}
  \end{subfigure}
  \caption{End-to-end THP allocation latency for successful compaction-triggering THP requests under favorable, random, and adversarial placement of low-cost pageblocks.}
  \label{fig:eval-topology-thp-latency}
\end{figure}

\begin{figure}[h]
  \begin{subfigure}[t]{0.85\columnwidth}
    \centering
    \includegraphics[width=\linewidth]{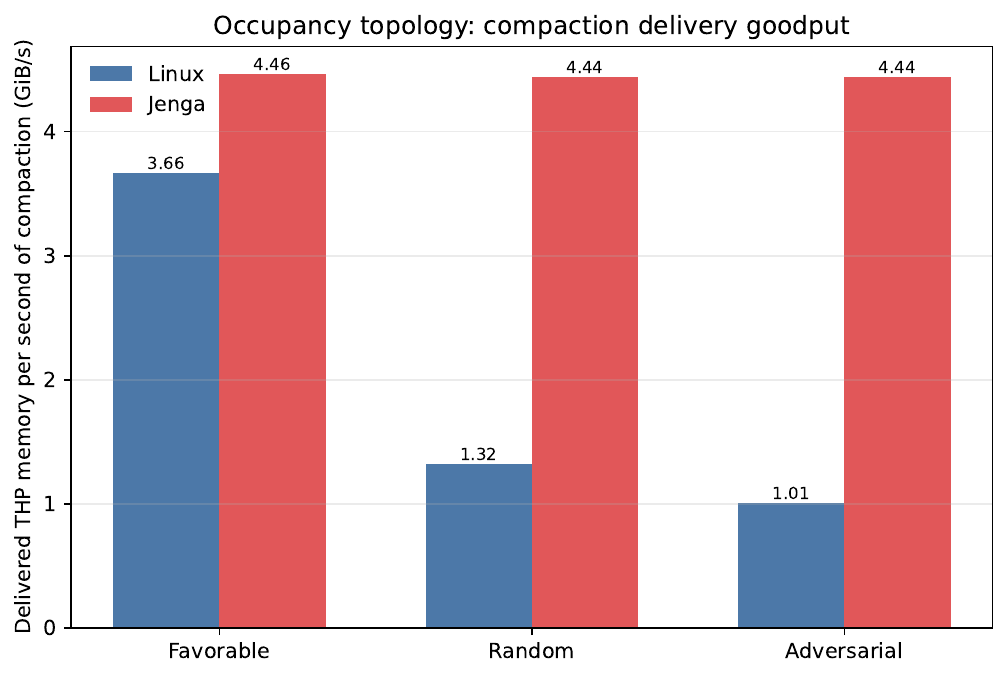}
    \caption{Goodput: variable occupancy.}
    \label{fig:eval-goodput-occupancy}
  \end{subfigure}
  \hfill
  \begin{subfigure}[t]{0.85\columnwidth}
    \centering
    \includegraphics[width=\linewidth]{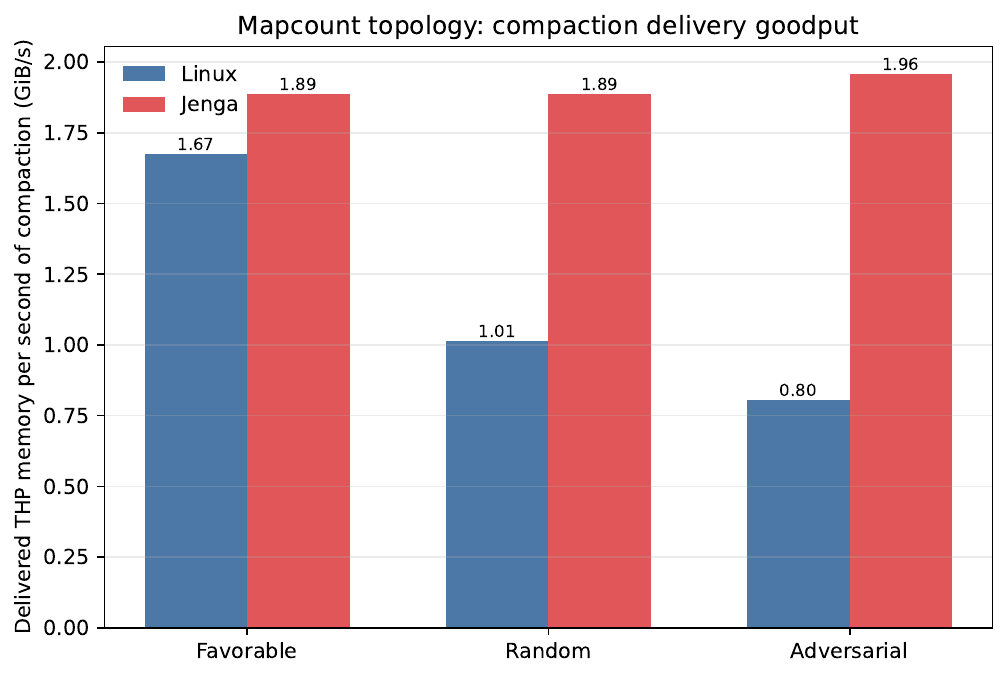}
    \caption{Goodput: variable mapcount.}
    \label{fig:eval-goodput-mapcount}
  \end{subfigure}
  \caption{Delivered THP memory per second under favorable, random, and adversarial placement of low-cost pageblocks.}
  \label{fig:eval-topology-goodput}
  \vspace*{-5mm}
\end{figure}

With our evaluation, we seek to answer three questions:
\begin{itemize}
\item \textbf{RQ1: } Does \sysname find low-cost pageblocks regardless of their physical location? (\S\ref{sec:eval-topology})
\item \textbf{RQ2: } Does this increase compaction efficiency (\S\ref{sec:eval-topology}, \S\ref{sec:eval-applications})?
\item \textbf{RQ3: } Do these improvements reduce application overhead under fragmentation (\S\ref{sec:eval-applications}, \S\ref{sec:eval-redis})?
\end{itemize}

A \emph{delivered THP} is a successful 2\,MiB THP allocation request that triggered direct compaction.
We define compaction \emph{goodput} as delivered THP memory divided by time spent in direct compaction (\S\ref{sec:methodology:setup}).

\subsection{Location-Independent Candidate Selection}
\label{sec:eval-topology}

Section~\ref{sec:motiv-selection} showed that Linux source selection depends on where cheap pageblocks lie relative to its scanners.
We revisit the same favorable, random, and adversarial layouts to test whether \sysname removes this spatial dependence.
Each layout contains the same population of cheap and expensive pageblocks, changing only their physical placement.
A location-independent policy should therefore behave similarly in all three.

Figure~\ref{fig:eval-topology-thp-latency} shows that \sysname selects by cost rather than
address order. When occupancy varies, its p99 THP allocation latency remains between
0.71 and 0.72\,ms across all layouts, while its reduction over Linux grows from
2.6$\times$ in the favorable case to 8.85$\times$ in the random case.
When cost differs only because of mapcount, \sysname remains between 1.33 and
1.44\,ms and reduces p99 by 2.0--2.8$\times$. Its goodput is similarly stable, as illustrated in Figure~\ref{fig:eval-topology-goodput}.
Relative to Linux it improves by up to 4.40$\times$ for occupancy and
2.45$\times$ for mapcount. The widening advantage under unfavorable placement
is the expected result of indexed candidate discovery, as \sysname is able to find the same
low-cost classes even when their physical memory placement changes.

\mybox{\sysname is able to cheaply locate low-cost compaction candidates, via its bucket index, irregardless of where they reside in physical memory, which helps reduce compaction-triggering THP allocation request latency and increase the delivered contiguity throughput.}

\subsection{Application Performance under Fragmentation}
\label{sec:eval-applications}

We next execute eight memory-intensive workloads without deliberate
fragmentation and under the four-class fragmented state described in
Section~\ref{sec:methodology}. Slowdown is fragmented wall time divided by the
same kernel's unfragmented wall time (\S\ref{sec:methodology:setup}).

\begin{figure*}[h]
  \centering
  \begin{subfigure}[t]{0.49\textwidth}
    \centering
    \includegraphics[width=\linewidth]{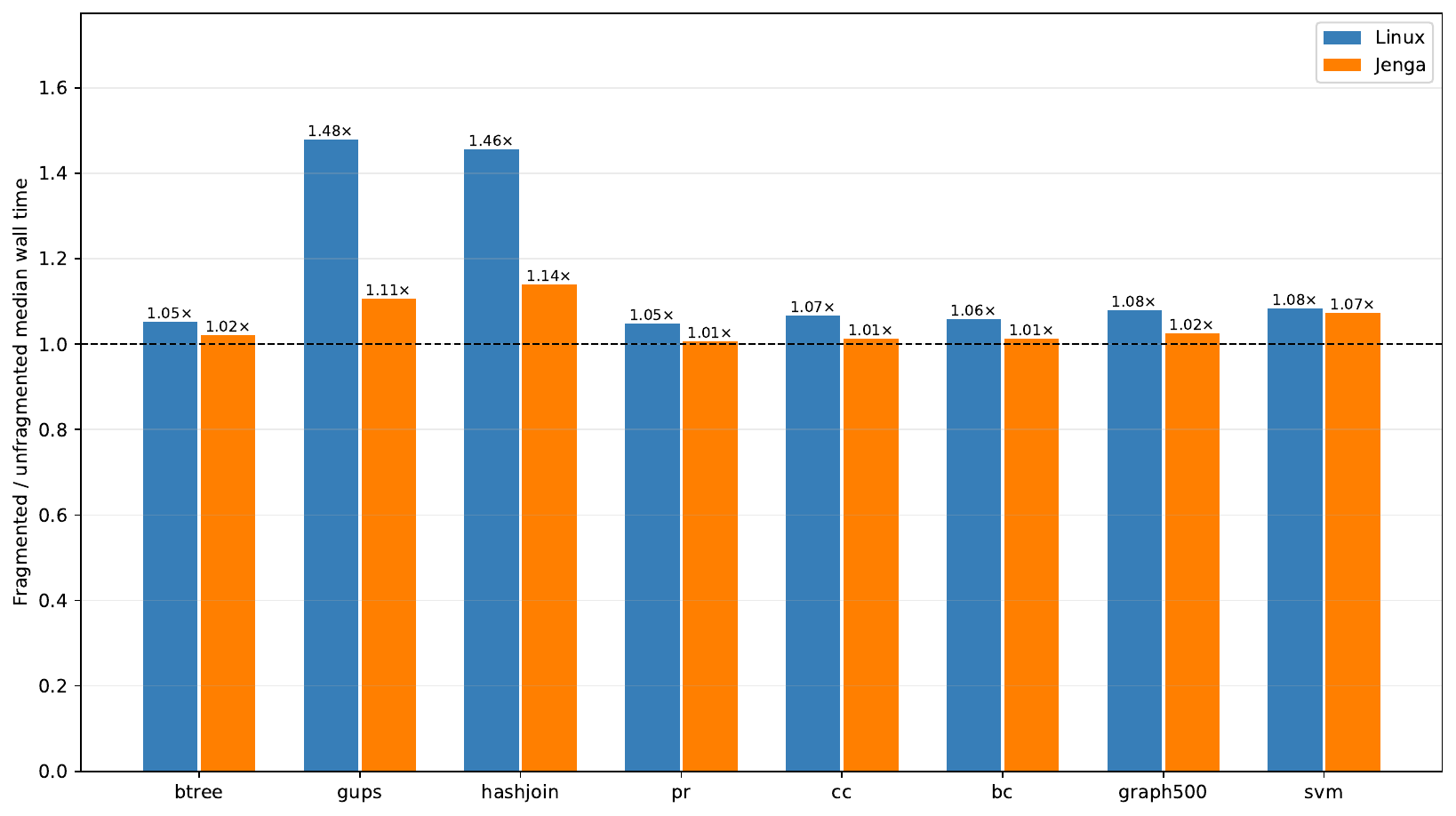}
    \caption{Application slowdown.}
    \label{fig:eval-trident-slowdown}
  \end{subfigure}
  \hfill
  \begin{subfigure}[t]{0.49\textwidth}
    \centering
    \includegraphics[width=\linewidth]{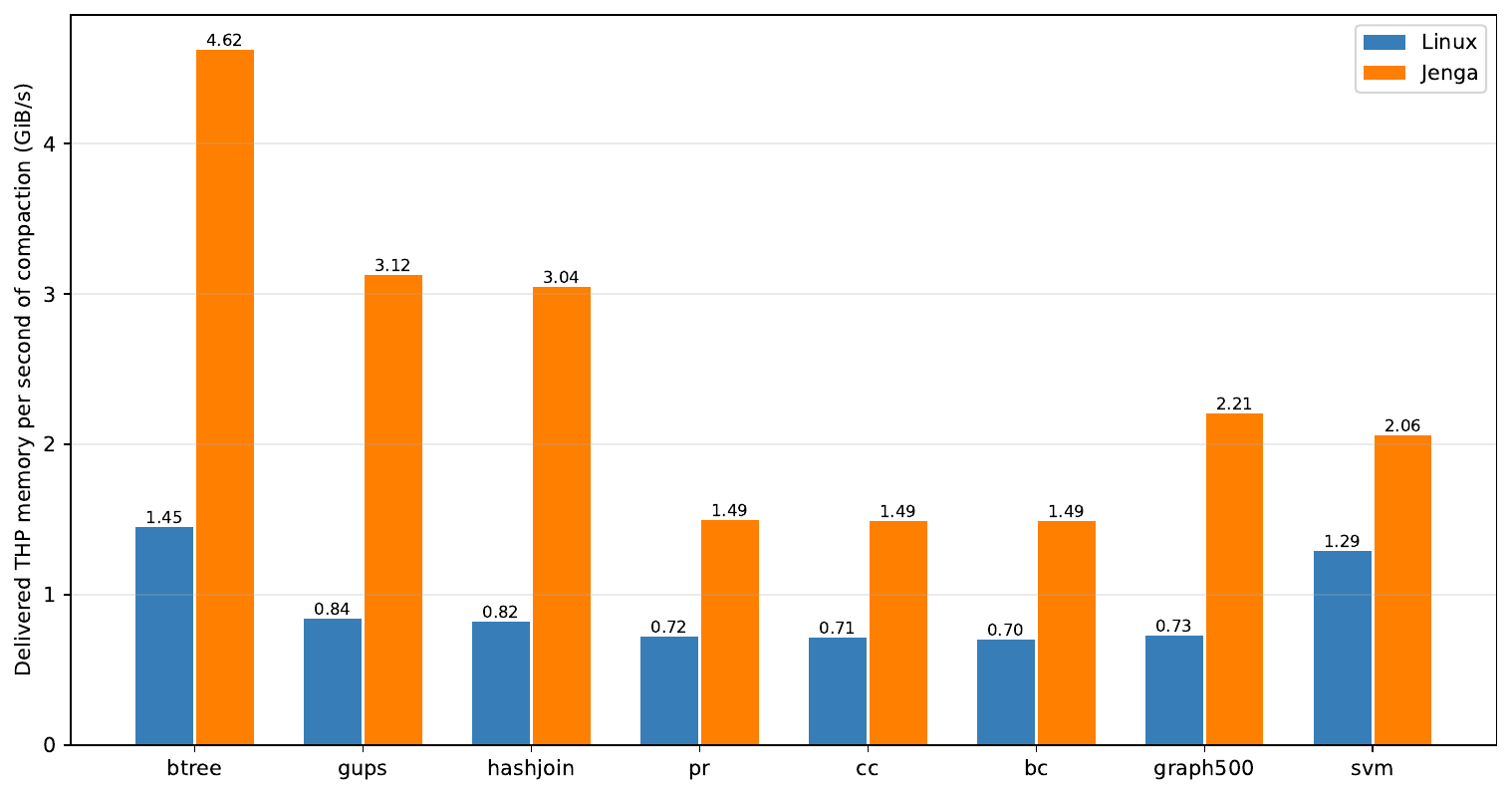}
    \caption{Compaction delivery goodput.}
    \label{fig:eval-trident-goodput}
  \end{subfigure}
  \caption{Application-level effect of fragmentation. Slowdown is normalized
  to each kernel's unfragmented execution; higher goodput is better.}
  \label{fig:eval-trident}
\end{figure*}

Figure~\ref{fig:eval-trident} shows the results.
\sysname improves compaction goodput by 1.60--3.80$\times$ across the workloads.
The largest application gains occur for GUPS
and Hashjoin.
The fragmentation performance overhead falls from 48\% and 46\% with Linux
to 11\% and 14\% with \sysnamex, respectively. The remaining workloads are less
sensitive to compaction, but generally remain close to their unfragmented
runtime. Thus, better candidate selection matters most when fault-time THP
provisioning is a substantial part of execution, without imposing a large
fragmentation penalty on the other workloads.

\mybox{\sysname enables applications to recover contiguity and thus map their footprints with larger pages faster under fragmentation, which alleviates translation pressure and is particularly beneficial for memory-intensive applications that stress the TLB.}

\subsection{Redis Case Study}
\label{sec:eval-redis}

\begin{figure}[h]
  \centering
  \begin{subfigure}[t]{0.85\columnwidth}
    \centering
    \includegraphics[width=\linewidth]{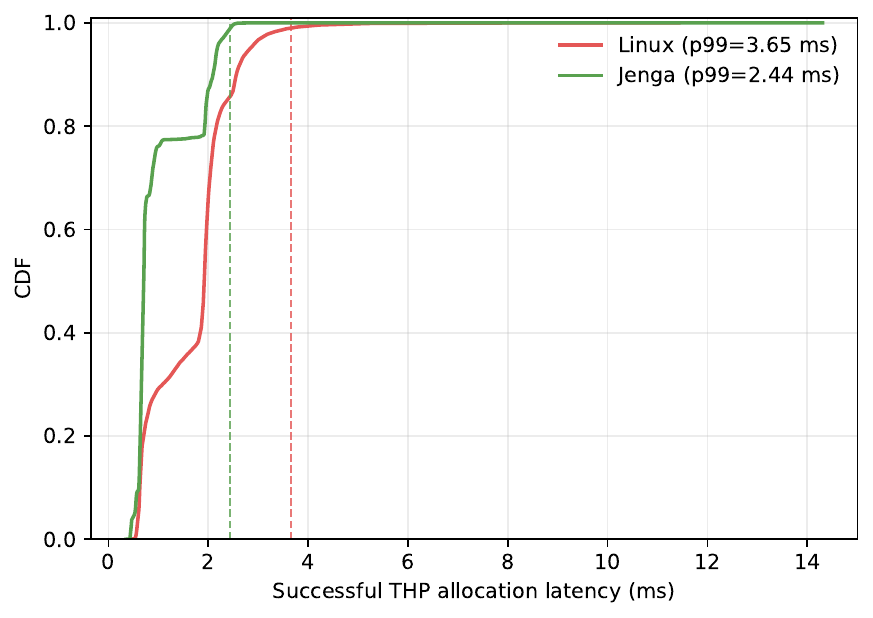}
    \caption{Successful compaction-triggering THP requests.}
    \label{fig:eval-redis-thp-cdf}
  \end{subfigure}
  \hfill
  \begin{subfigure}[t]{0.85\columnwidth}
    \centering
    \includegraphics[width=\linewidth]{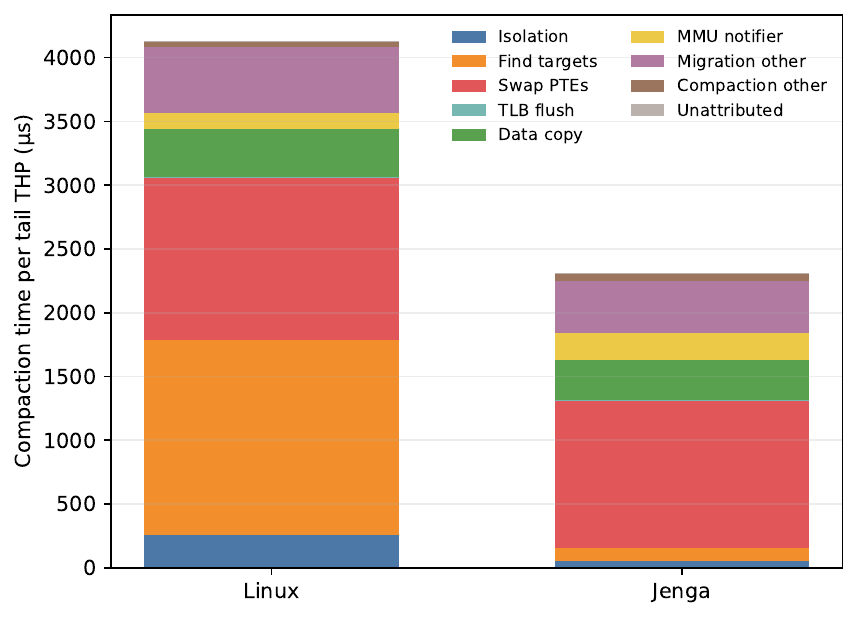}
    \caption{Compaction tail latency breakdown.}
    \label{fig:eval-redis-tail-breakdown}
  \end{subfigure}
  \caption{Redis THP allocation latency.}
  \label{fig:eval-redis-tail}
\end{figure}

We set up and run Redis as described in Section~\ref{sec:methodology:setup} and report throughput, latency and THP coverage (Table~\ref{tab:eval-redis}).
We also provide an allocation latency CDF and a breakdown of the tail allocation latency (Figure~\ref{fig:eval-redis-tail}).

\begin{table}[h]
  \centering
  \caption{Redis end-to-end performance.}
  \label{tab:eval-redis}
  \begin{tabular}{lccccc}
    \toprule
    & Throughput & p50 & p99 & THP \\
                  & (req/s) & (ms) & (ms) & coverage\\
    \midrule
    Linux (nofrag) & 1192.92 & 35.583  & 44.607  & 100.0\% \\
    Linux (frag) & 385.19  & 121.471 & 207.743 & 91.2\% \\
    \sysname (frag) & 610.49 & 63.135  & 170.367 & 99.9\%  \\
    \bottomrule
  \end{tabular}
\end{table}

Table~\ref{tab:eval-redis} shows that relative to fragmented Linux, \sysname improves throughput by 58.5\%, reduces
median latency by 48\%, reduces p99 latency by 18\%, and raises final THP
coverage from 91.2\% to 99.9\%.
It does not fully recover unfragmented performance, but substantially closes the gap.

At the kernel allocation path, \sysname reduces successful
comp\-action-triggering THP allocation p99 tail latency from 3.65 to 2.44\,ms
(Figure~\ref{fig:eval-redis-thp-cdf}).
Tail latency for compaction (Figure~\ref{fig:eval-redis-tail-breakdown}) is reduced from 4.13 to 2.31\,ms per request, primarily because destination discovery
falls from 1.53 to 0.11\,ms. PTE manipulation remains the largest tail
component, representing migration work that source selection cannot eliminate.
Across the complete run, \sysname delivers 2.27$\times$ more THP allocations per second of
direct compaction and reduces migrated memory per delivered 2\,MiB contiguity from 1.35 to
0.59\,MiB. This higher compaction efficiency explains how \sysname sustains
THP coverage and improves Redis request performance under fragmentation.

\mybox{\sysname reduces the compaction work per unit of recovered contiguity compared to vanilla Linux and is thus able to sustain Redis request throughput under fragmentation.}

\section{Related Work}
\label{sec:related}

\mypar{Compaction policies and candidate selection.}
MEGA and Trident are the closest precedents for selecting compaction work using region metadata.
MEGA~\cite{mega} computes a cost-benefit score for 2\,MiB physical blocks from mapped-page occupancy, mapping age, and access utilization.
Its periodic background compactor favors older, sparsely occupied, less active blocks to reduce data movement and interference.
Trident~\cite{trident} maintains free- and unmovable-page counts for 1\,GiB regions, evacuating sparse sources into dense destinations while excluding sources containing unmovable pages.
Illuminator~\cite{illuminator} addresses a related source of wasted work: migrating pages out of a block that cannot become fully free because it also contains unmovable allocations.
It identifies these hybrid pageblocks and skips them during huge-page compaction, while improving the clustering of unmovable allocations.
These systems establish the value of occupancy, migration feasibility, and access activity in candidate selection.
Translation Ranger~\cite{ranger} migrates pages in the background to make each VMA physically contiguous, choosing pages by target layout rather than by cost.
InfiniDefrag~\cite{infinidefrag} avoids guest compaction, which it finds costs up to 51\% of Redis throughput, by letting the hypervisor remap an effectively unbounded guest-physical address space.

\mypar{Fragmentation avoidance and allocator metadata.}
Allocation policies influence the availability of contiguous memory before compaction begins.
Mansi and Swift~\cite{mansi2024characterizingphysicalmemoryfragmentation} characterize fragmentation in deployed Linux systems, identifying the file cache and reclamation as major contributors.
Contiguitas~\cite{contiguitas} identifies scattered unmovable allocations as a major obstacle to contiguity in Meta's datacenters.
Contiguity-aware paging~\cite{capging} opportunistically builds contiguity, directing allocations to different parts of physical memory, reducing fragmentation pressure.
LLFree~\cite{llfree} maintains per-2\,MiB allocation information and uses placement policies to reduce fragmentation.
Contiguitas~\cite{contiguitas} confines unmovable allocations through OS changes and separately proposes hardware support for migrating pages that must remain accessible.
At the userspace allocator level, Temeraire~\cite{termaire} arranges heap allocations to improve huge-page coverage.
These systems demonstrate the importance of placement and maintained allocation state.

\mypar{Page migration and TLB synchronization.}
Nimble~\cite{nimble} improves migration through native THP migration, parallel copying, concurrent page migration, and page exchange.
Page-access tracking~\cite{amit17tlb}, lazy invalidation~\cite{latr}, and optimizations to Linux's shootdown protocol~\cite{amit20tlb} reduce the cost of TLB coherence.
Contiguitas~\cite{contiguitas} also examines how target TLBs affect page unavailability during software migration and proposes hardware that permits access during migration.

\mypar{Large page management policies.}
Memory policies determine which applications and regions receive large pages.
Ingens~\cite{ingens} coordinates large page management and limits compaction interference by avoiding frequently accessed pages.
HawkEye~\cite{hawkeye} and Elastic Translations~\cite{elastic} guide promotion using access coverage or hardware measurements of translation overheads.
EMD~\cite{emd} uses a similar approach to rank huge pages by the density of unused memory and prioritize de-bloating.
CBMM~\cite{cbmm} and eBPF-mm~\cite{ebpfmm} use empirical cost-benefit models and aggregated profiling information to guide memory management policy.
Our investigation concerns the selection and cost of physical compaction that supplies contiguity to such policies.

\mypar{Relaxing contiguity requirements.}
Architectural proposals relax the physical-contiguity requirements of large translations.
Perforated Page~\cite{perforated} supports holes within large pages through additional translation machinery, while Mosaic Pages~\cite{mosaic} compresses translations for physically discontiguous pages into a TLB entry.
Both require changes to translation hardware and OS support.
\sysname focuses on conventional 2\,MiB THP requirements and on the cost of recovering the required contiguity.

\section{Conclusion}
\label{sec:conclusion}
We characterize Linux memory compaction, and identify limitations and inefficiencies in the current implementation regarding migration candidate discovery and selection.
We design \sysnamex, a metadata-driven extension for the Linux memory compaction subsystem, that maintains an index that tracks compaction cost per memory block, and uses this cost estimation to guide compaction to compaction-favorable parts of the physical address space, and brings compaction latency down to levels that can be tolerated by fault-time allocations.
Our evaluation shows that under fragmentation \sysname improves compaction throughput, enabling memory-intensive applications to use direct compaction on the fault path, with acceptable latency, to map their footprint faster with 2\,MiB pages, speeding up their execution.


\bibliographystyle{ACM-Reference-Format}
\bibliography{refs}

\end{document}